\documentclass[aps,prx,twocolumn,superscriptaddress,amsmath,amssymb,floatfix]{revtex4-2}

\usepackage{graphicx}
\usepackage{bm}
\usepackage{xcolor}
\usepackage[colorlinks=true,linkcolor=blue,citecolor=blue,urlcolor=blue,hypertexnames=false]{hyperref}

\newcommand{\Od}{\Omega_d}

\begin{document}

\title{Geometric Connection Induced Photonic Transitions}

\author{Divij Ramesh Nalge}
\affiliation{Division of Physics and Applied Physics, School of Physical and Mathematical Sciences,
Nanyang Technological University, Singapore 637371, Singapore}

\author{Justin C.~W.~Song}
\affiliation{Division of Physics and Applied Physics, School of Physical and Mathematical Sciences, Nanyang Technological University, Singapore 637371, Singapore}

\author{Y.~D.~Chong}
\email{yidong@ntu.edu.sg}
\affiliation{Division of Physics and Applied Physics, School of Physical and Mathematical Sciences, Nanyang Technological University, Singapore 637371, Singapore}
\affiliation{Centre for Disruptive Photonic Technologies, Nanyang Technological University, Singapore 637371, Singapore}

\date{\today}

\begin{abstract}
  Modulating the permittivity of a photonic crystal in time and space can transfer light efficiently from one band to another.  This process, which has applications in devices like optical isolators, is usually modeled with a coupled-mode theory (CMT) utilizing a fixed basis of unmodulated modes.  Here, we present a moving-basis CMT description that incorporates drive-induced deformations to the photonic modes via the geometric connection.  Even if the CMT is truncated to only two modes, the geometric content enables it to give highly accurate predictions, as validated against full-wave simulations.  We show several scenarios where the moving-basis CMT succeeds while standard fixed-basis CMT struggles: the inhibition of mode conversion by drive-induced detuning, the occurrence of strong photonic mode conversion under subharmonic driving, and orientation-dependent Rabi oscillation when driving in a parametric loop.  In all these cases, the moving-basis CMT quantitatively matches full-wave simulations using no spectator modes from other bands.  Thus, the quantum geometric description provides a compact predictive framework for interband mode conversion in photonic crystals, for either fundamental or subharmonic driving.
\end{abstract}

\maketitle

A photonic crystal (PhC) subject to a time-periodic modulation, or drive, can efficiently transfer light between frequency bands \cite{Joannopoulos2008, Winn1999}.  This process is analogous to electronic transitions in crystalline materials, and has important applications in photonics, including magnet-free optical isolators and on-chip frequency shifters \cite{Yu2009, YuFan2010, Lira2012, CastellanosMunoz2014, Hu2021}.  Our understanding of it is rooted in the seminal work of Winn~\textit{et al.}~\cite{Winn1999}, based on photonic coupled-mode theory (CMT) \cite{HausHuang1991}, whereby a discrete effective Schr\"odinger equation is constructed from a truncated basis of PhC modes.  Unlike full-wave simulations of Maxwell's equations, which involve no relevant approximations other than spatio-temporal discretization \cite{Yee1966, Oskooi2010}, CMT typically uses a severely truncated basis as an approximation.  Nonetheless, it is not just conceptually useful but also often remarkably accurate: even a two-mode CMT, using only the source and target mode, may sometimes suffice to quantitatively describe a photonic transition \cite{Winn1999}.

Conventional CMT uses the modes of an unperturbed system as a fixed basis, with the drive entering via the couplings between those basis states \cite{HausHuang1991}, omitting the deformations that the drive may impose on the modes themselves.  Previous works have sought to augment this description via ``moving'' bases of instantaneous modes, to describe adiabatically tapered PhC waveguides \cite{Johnson2002} and time-varying media \cite{Minkov2018, Stevens2026}; in quantum systems, a similar idea has been used in adiabatic perturbation theory to derive corrections to adiabatic following \cite{Rigolin2008, Weinberg2016, RodriguezVega2018}.  Importantly, such basis variations can be expressed using the interband geometric (Berry) connection, which describes the geometric structure of state space \cite{Berry1984, Onoda2006, RaghuHaldane2008}.  In condensed-matter systems, resonant parametric driving (e.g., coherent optical illumination) has been shown to provide a window into quantum geometry \cite{Gritsev2012, Morimoto2016, deJuan2017, Kolodrubetz2017, Ozawa2018, Ahn2022}; in photonics, these geometrical properties have also been probed in a microcavity \cite{Gianfrate2020}, and may also be accessible via polarization-resolved interferometry \cite{Bleu2018}, but their role in driven PhCs is largely unexplored.

\begin{figure*}
\includegraphics[width=\textwidth]{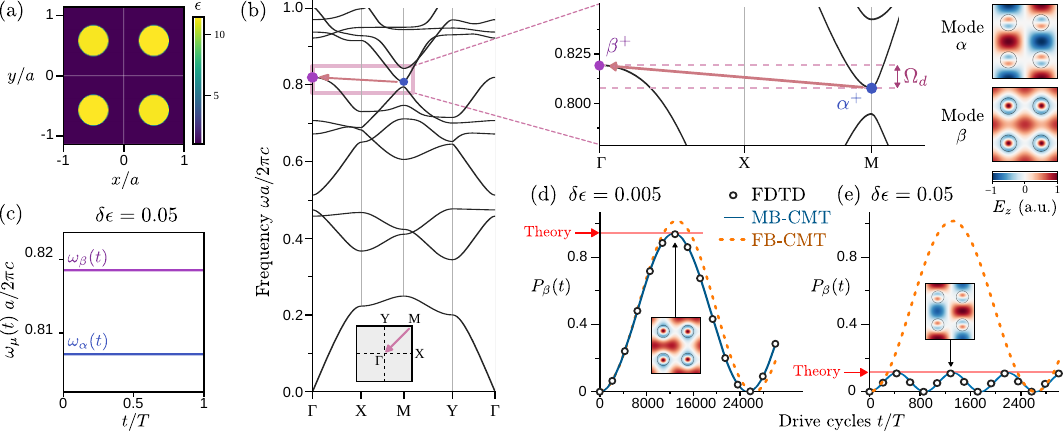}
\caption{(a) Background permittivity $\varepsilon_b$ for a rectangular photonic crystal with $r=0.25a$ and $\eta=0.14$.  (b) Unmodulated transverse magnetic (TM) bandstructure.  The source mode $\alpha$ and target mode $\beta$ are band-edge modes at the M and $\Gamma$ points respectively.  Their $E_z$ field profiles are shown in the far-right inset.  (c) Plot of the instantaneous eigenfrequencies $\omega_{\alpha,\beta}(t)$ over one modulation cycle, with $\delta\varepsilon = 0.05$.  Each curve varies by $\lesssim 10^{-5} \cdot 2\pi c/a \ll \Delta_{\beta\alpha}$.  (d) Plot of target energy $P_\beta$ versus $t$ at $\delta\varepsilon=0.005$, using the moving-basis coupled-mode theory (MB-CMT), fixed-basis coupled-mode theory (FB-CMT), and full-wave (FDTD) simulations. (e) The same at $\delta\varepsilon=0.05$, where FB-CMT predicts complete mode conversion, while the MB-CMT and FDTD show a suppressed transition with peak $P_\beta \approx 0.11$.  In (d,e), horizontal red lines show the peak $P_\beta$ predicted from Eq.~\eqref{eq:rabi}, and insets show $E_z$ profiles from the FDTD simulations at marked times.}
\label{fig:caseA}
\end{figure*}

Here, we present a moving-basis CMT (MB-CMT) model for resonant and sub-resonant time-periodic modulations in PhCs \cite{Berry1984, Johnson2002}.  The MB-CMT incorporates drive-induced frequency shifts and mode deformations via the interband geometric connection, providing a minimal yet highly predictive description of mode conversion.  We show that the two-mode MB-CMT, using no spectator modes from other bands, achieves quantitative agreement with full-wave simulations \cite{Yee1966, Oskooi2010} across multiple scenarios where comparably-truncated fixed-basis CMT (FB-CMT) fails.  In one case, two-mode MB-CMT correctly predicts the inhibition of a transition, whereas two-mode FB-CMT predicts the opposite case of complete conversion.  In a second set of scenarios, two-mode MB-CMT successfully describes near-complete mode conversion under subharmonic driving, while FB-CMT fails to reach the right result.  By combining the geometry-aware mode couplings with the spatiotemporal symmetries of the driven PhC, we derive expressions for the rate and efficiency of mode conversion, setting the conditions under which strong mode conversion occurs under even or odd subharmonics.  Notably, subharmonic resonances have been found in spin systems and classical optical cavities~\cite{Romhanyi2015, Beijersbergen1992, Silveri2017}, but have been challenging to study in PhCs, partly due to the limitations of FB-CMT models.  Low-frequency driving also has special importance in photonics due to the drive frequency ceilings of integrated electro-optic modulators \cite{Dong2008, CastellanosMunoz2014, Wang2018, Zhang2019, Valdez2022, Valdez2023, Lira2012, Zhang2019, Hu2021}.  In a third example, we show that a PhC subjected to a loop driving protocol can exhibit a geometric Rabi oscillation, whereby a mode transition is affected by the loop orientation and quantum geometry.  Analogous phenomena have been observed in experiments on circular dichroism in quantum Hall systems \cite{Tran2017, Tran2018, Asteria2019} and diamond qubits \cite{Yu2020}.  We show that the effect manifests clearly in appropriately-designed PhCs with two dielectric modulation parameters; in a representative example, the interband mode conversion rate undergoes a 38-fold variation when the loop orientation is switched.  These results open up new possibilities for using the geometry of Bloch modes to better understand, and control, mode conversion in PhCs.

\textit{Resonant transitions.}---We first discuss resonant transitions between a pair of nondegenerate PhC modes.  For specificity, we focus on two-dimensional (2D) PhC modes in the transverse magnetic (TM) polarization, which have nonvanishing off-plane electric displacement field $D_z$ and in-plane magnetic fields $B_x$ and $B_y$; however, the ideas are generalizable to 2D transverse electric or three-dimensional PhCs.  We cast Maxwell's equations for 2D TM fields into the Schr\"odinger form \cite{Joannopoulos2008}
\begin{equation}
  i\partial_t|\Psi(t)\rangle=L(t)|\Psi(t)\rangle, 
  \label{eq:maxwell}
\end{equation}
where $|\Psi\rangle=(D_z,B_x,B_y)^{\rm T}$, and $L(t)$ depends on a real dielectric function $\varepsilon(\mathbf{r}, t)$.  We assume $\varepsilon(\mathbf{r}, t)$ varies with time but maintains the same spatial periodicity, with the modulations weak enough not to qualitatively alter the bandstructure.  At each $t$, $L(t)$ is self-adjoint in an energy inner product \cite{Joannopoulos2008}, with orthogonal Bloch eigenmodes:
\begin{equation}
  L(t) \, |u_\mu(t)\rangle
  = \omega_\mu(t) |u_\mu(t)\rangle, \;\;\; \omega_\mu(t) \in \mathbb{R}^+.
  \label{eq:inst}
\end{equation}
We omit negative-frequency modes, assuming the modulations are weak and parametric photon pair generation negligible \cite{Scully1997, Nation2012, Galiffi2022}.
Via the energy inner product, we can define dual modes $\langle v_\mu|$ such that $\langle v_\mu|u_\nu\rangle=\delta_{\mu\nu}$ \cite{Joannopoulos2008, RaghuHaldane2008}.


Consider a transition between a source mode $\alpha$ and target mode $\beta$, with $\omega_\alpha(t) < \omega_\beta(t)$, and take the ansatz
\begin{equation}
  |\Psi(t)\rangle=
  \sum_{\mu}
  a_\mu(t)|u_\mu(t)\rangle.
  \label{eq:ansatz}
\end{equation}
With the above normalization, $|a_\mu|^2$ is the energy in mode $\mu$.  The sum runs over $\alpha$, $\beta$, and optional spectator modes; a key aim of CMT is to truncate to as few spectators as possible (ideally none) while faithfully modeling the system.  In the standard fixed-basis CMT (FB-CMT) formulation, the truncated basis is chosen from the fixed eigenmodes of the unmodulated PhC \cite{HausHuang1991, Winn1999, YuFan2010}.  Alternatively, a moving-basis CMT (MB-CMT) keeps the instantaneous basis states \cite{Johnson2002, Minkov2018, Stevens2026, Rigolin2008, Weinberg2016, RodriguezVega2018}.  We will see that the latter provides a compact and remarkably accurate description of interband conversion in PhCs, for both fundamental and subharmonic modulations.

Let us extract the dynamical phase factors to define the slowly-varying amplitudes \cite{Kolodrubetz2017, Johnson2002}
\begin{equation}
  b_\mu(t) = a_\mu(t)\, e^{i\Phi_\mu(t)},
  \label{eq:fixb}
\end{equation}
where $\Phi_\mu(t) = \int^t\omega_\mu(t')\,dt'$.  Plugging this into Eq.~\eqref{eq:ansatz}, and projecting  with the dual modes, gives
\begin{align}
  i\dot b_\mu &= \sum_{\nu} K_{\mu\nu}(t)\, b_\nu(t),
  \label{eq:mcmt} \\
  K_{\mu\nu}(t) &=  \mathcal{A}_{\mu\nu}(t) e^{i[\Phi_\mu(t)-\Phi_\nu(t)]}.
  \label{eq:moving}
\end{align}
where $\mathcal{A}_{\mu\nu}(t) = - i \langle v_\mu|\partial_t | u_\nu\rangle$ is the interband geometric connection in $t$ space.  The diagonal (intraband) terms are of order $|\dot\omega_\mu/\omega_\mu|$ and can be shown to be negligible \cite{SM}.  Using Eq.~\eqref{eq:inst} with an appropriate gauge, we obtain
\begin{equation}
  \mathcal{A}_{\mu\nu}(t)
  = \frac{i\omega_\mu(t) \int d^2r\; \dot\varepsilon
    \, E^{*}_\mu E_\nu}{\omega_\nu - \omega_\mu}
  \;\;\textrm{for}
  \;\;\mu\ne\nu,
  \label{eq:K}
\end{equation}
where $E_\mu$ is the off-plane electric field for mode $\mu$ \cite{SM}.  Note that $\mathcal{A}_{\mu\nu} = (\omega_\mu/\omega_\nu)\, \mathcal{A}_{\nu\mu}^*$.

Assuming the modulation has temporal period $T$, with the $|u_\mu\rangle$'s and $\omega_\mu$'s likewise periodic, we can take
\begin{equation}
  \Phi_\mu(t) = \bar{\omega}_\mu t + \theta_\mu(t),
\end{equation}
where $\bar{\omega}_\mu = T^{-1}\int_0^T\omega_\mu(t) \,dt$ is the period-averaged eigenfrequency and $\theta_\mu(t)$ is a phase variation
that satisfies $\dot{\theta}_\mu = \omega_\mu(t) - \bar{\omega}_\mu$.  Thus, Eq.~\eqref{eq:moving} becomes
\begin{align}
  K_{\mu\nu}(t) = C_{\mu\nu}(t)\, e^{i\Delta_{\mu\nu} t}, \;\;\;
  C_{\mu\nu}(t) \equiv \mathcal{A}_{\mu\nu}(t) \, e^{i\theta_{\mu\nu}},
  \label{eq:Cdef}
\end{align}
where $\Delta_{\mu\nu} \equiv \bar{\omega}_\mu - \bar{\omega}_\nu$ is the mean frequency difference, and $\theta_{\mu\nu}\equiv\theta_\mu-\theta_\nu$.  Note that $C_{\mu\nu}(t)$ has period $T$.


Meanwhile, the FB-CMT employs static modes $|\tilde{u}_\mu\rangle$ and eigenfrequencies $\tilde{\omega}_\mu$, with amplitude equations
\begin{align}
  i \dot{\tilde{b}}_\mu &= \sum_{\nu}\tilde{C}_{\mu\nu}(t) \,
  e^{i\tilde{\Delta}_{\mu\nu}t} \,\tilde{b}_\nu,
  \label{eq:fbcmt} \\
  \tilde{C}_{\mu\nu}(t)
  &= - \tilde{\omega}_\mu \,
  \int d^2r\; \delta \varepsilon(\mathbf{r},t)\,
  \tilde{E}^{*}_\mu \tilde{E}_\nu,
  \label{eq:fbcmt_k}
\end{align}
where $\tilde{\Delta}_{\mu\nu} \equiv \tilde\omega_\mu-\tilde\omega_\nu$ is the static frequency difference, and $\delta \varepsilon(\mathbf{r},t) \equiv \varepsilon(\mathbf{r},t) - \varepsilon_b$ where $\varepsilon_b(\mathbf{r})$ is the unmodulated dielectric function.  As in the MB-CMT, Eq.~\eqref{eq:fbcmt} is meant to be truncated to a minimal set of modes.  Eq.~\eqref{eq:fbcmt_k} is stated to lowest order, analogous to non-adiabatic first-order perturbation theory~\cite{Winn1999}; it can be contrasted with Eq.~\eqref{eq:K}, which incorporates the drive-induced modal deformations through the appearance of $\dot\varepsilon$ and the use of the instantaneous eigenfrequencies and eigenmodes.  In the Supplemental Materials, we explain in detail how Eqs.~\eqref{eq:fbcmt}--\eqref{eq:fbcmt_k} can be derived from the MB-CMT \cite{SM}.

\begin{figure}
\includegraphics[width=\columnwidth]{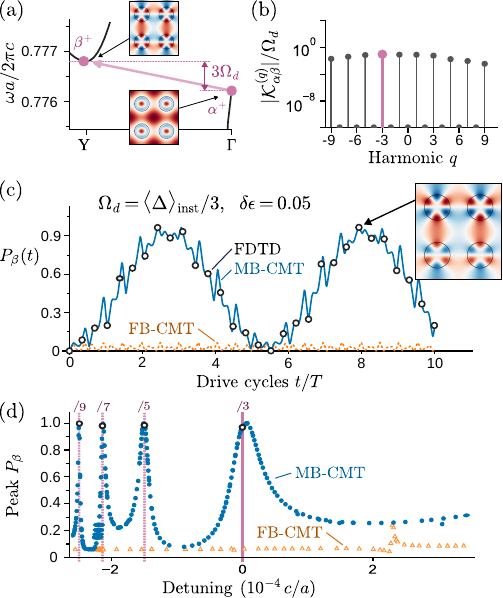}
\caption{(a) Transition between two nearly-degenerate modes ($\alpha^+=\Gamma_7$ and $\beta^+=Y_8$).  The PhC design is the same as in Fig.~\ref{fig:caseA}, but with $r=0.3a$ and $\eta=0.11$.  Inset: modal $E_z$ profiles. (b) Plot of $|\mathcal{C}^{(p)}_{\beta\alpha}|/\Od$ versus $p$, showing a multitude of odd harmonics up to high orders. (c) Plot of $P_\beta$ versus $t$ at $\Omega_d=\Delta_{\beta\alpha}/3$, using MB-CMT (blue line), FB-CMT (orange dashes), and FDTD (circles).  The MB-CMT and FDTD results agree, while FB-CMT predicts no transition.  Inset: FDTD field profile near a transition peak.  (d) Peak of $P_\beta$ versus drive detuning $3\Od-\Delta_{\beta\alpha}$.  MB-CMT, FB-CMT, and FDTD results are obtained from the maximum overlaps found within $20$ drive cycles; the peaks at odd subharmonics shown by MB-CMT and FDTD are consistent with Eq.~\eqref{eq:rabi}.  In (c)--(d), the modulation amplitude is $\delta\varepsilon = 0.05$.}
\label{fig:sub}
\end{figure}

We test the MB-CMT and FB-CMT against full-wave simulations using the finite-difference time-domain (FDTD) method \cite{Yee1966, Oskooi2010, SM}.  We start with direct resonant transitions in a representative two-dimensional (2D) PhC [Fig.~\ref{fig:caseA}(a)], comprising dielectric rods in a rectangular lattice with period $a$ in $x$, and $a' \equiv (1+\eta)a$ in $y$, with each rod having permittivity 11.36 and radius $r$, surrounded by air.  Fig.~\ref{fig:caseA}(b) shows the unmodulated band diagram.  We modulate the rod permittivity by $\delta\varepsilon \cdot \cos[\Delta\bm k\cdot \mathbf{r}-\Od t]$, with $\Od$ and $\Delta\mathbf{k}$ matching a chosen $\alpha\to\beta$ transition [Fig.~\ref{fig:caseA}(b,c)].  We initially set $a_\alpha=1$, with all other amplitudes zero~\cite{Galiffi2022,Nation2012}, and track $P_\beta$, the energy in mode $\beta$; for MB-CMT we take $P_\beta = |b_\beta|^2$, and for FB-CMT and FDTD we take $P_\beta = |\langle\tilde{v}_\beta|\Psi(t)\rangle|^2$, projecting onto the unmodulated eigenmode.  For weak modulation, $\delta\varepsilon \ll 1$, we find that for most choices of $\alpha$ and $\beta$ the two-mode MB-CMT and FB-CMT give very similar results, with both also agreeing with the FDTD simulations, consistent with the established success of the CMT framework \cite{Winn1999}.  However, there are also cases of substantial disagreement.  For the band-edge modes marked in Fig.~\ref{fig:caseA}(b), we plot $P_\beta(t)$ versus $t$ for $\delta\varepsilon = 0.005$ in Fig.~\ref{fig:caseA}(d), and $\delta\varepsilon = 0.05$ in Fig.~\ref{fig:caseA}(e).  (These amplitudes are comparable to what optical and electro-optic modulators can achieve  \cite{Lira2012, CastellanosMunoz2014, Hu2021, Dong2008, Wang2018, Zhang2019, Valdez2022, Valdez2023}.)  In Fig.~\ref{fig:caseA}(d), two-mode MB-CMT and FB-CMT both predict a near-complete transition; the MB-CMT results peak at $P_\beta \approx 0.94$, within $0.1\%$ of the FDTD results, while the FB-CMT results are off by $\approx7\%$.  More remarkably, in Fig.~\ref{fig:caseA}(e) the two-mode MB-CMT correctly shows an inhibited transition (peak $P_\beta \approx 0.11$), which is attributable to a drive-induced shift in $\Delta_{\mu\nu}$ \cite{SM}, and this is not captured by the two-mode FB-CMT.

We can also derive an estimation of the transition rates and peaks.  As Eq.~\eqref{eq:Cdef} has period $T = 2\pi/\Od$, it can be decomposed into a Fourier series, with coefficients
\begin{equation}
  \mathcal{C}^{(p)}_{\beta\alpha} = \frac{1}{T} \int_0^T
  C_{\beta\alpha}(t)\, e^{ip\Od t}\;dt.
  \label{eq:fourier}
\end{equation}
Retaining only harmonic $p$ in $C_{\beta\alpha}$, and likewise $-p$ in $C_{\alpha\beta}$, Eqs.~\eqref{eq:mcmt} and \eqref{eq:Cdef} yield the Rabi-type solution \cite{SM}
\begin{align}
  \begin{aligned}
  P_\beta(t) &\approx \frac{\bar{\omega}_\beta}{\bar{\omega}_\alpha}\,
  \frac{\gamma_p^2}{\gamma_p^2+(\delta_p/2)^2}
  \,\sin^2\!\Big(t\sqrt{\gamma_p^2 + (\delta_p/2)^2}\Big), \\
  \gamma_p &= \sqrt{\bar{\omega}_{\alpha}/\bar{\omega}_{\beta}}\,
  \big|\mathcal{C}^{(p)}_{\beta\alpha}\big|,
  \;\;\; \delta_p= p\Od - \Delta_{\beta\alpha}.
  \end{aligned}
  \label{eq:rabi}
\end{align}
In Fig.~\ref{fig:caseA}(d,e), the red horizontal lines show the peaks of $P_\beta$ predicted by Eq.~\eqref{eq:rabi} for $p = 1$.  They closely match the full MB-CMT and FDTD results.

\textit{Subharmonic transitions.}---The MB-CMT framework can describe subharmonic ($\Od < \Delta_{\beta\alpha}$) transitions not easily accounted for in FB-CMT.  In Fig.~\ref{fig:sub}(a), we show a choice of $\alpha$, $\beta$ modes at $\Gamma$ and Y respectively.  As shown in Fig.~\ref{fig:sub}(b),
$C_{\beta\alpha}(t)$ contains strong odd harmonics up to high orders (this is not always the case; e.g., in Fig.~\ref{fig:caseA}, the $p=\pm1$ harmonics dominate).  Eq.~\eqref{eq:rabi} thus predicts strong transitions when $\Od \approx \Delta_{\beta\alpha}/p$ for odd $p$; the absence of even orders can be explained by a momentum-parity selection rule \cite{SM}.  We verify the two-mode MB-CMT against FDTD in Fig.~\ref{fig:sub}(c) for $p = 3$, and in Fig.~\ref{fig:sub}(d) for a range of $\Od$.  By contrast, the two-mode FB-CMT wrongly predicts $P_\beta \approx 0$, as shown by the orange dashes.  In the Supplemental Materials, we present another transition that gives strong mode conversion for even harmonics, due to different symmetries \cite{SM}.


\begin{figure}
\includegraphics[width=\columnwidth]{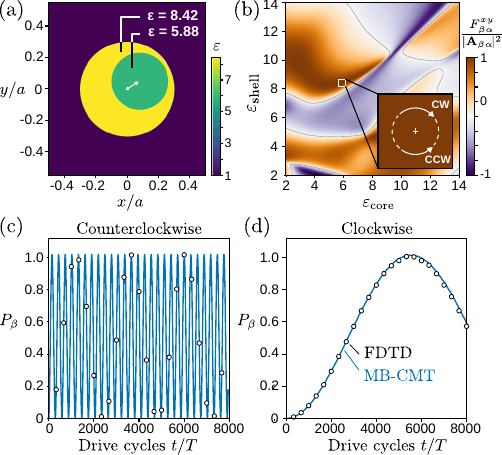}
\caption{(a) Dielectric function of a rectangular-lattice PhC with $\eta=0.10$.  The rods are replaced by core--shell structures with $\varepsilon_{\textrm{core}} = 5.88$, $\varepsilon_{\textrm{shell}} = 8.42$ unmodulated.  The shells have radius $0.3a$, while the cores have radius $0.18a$ and are displaced by $(0.08a,0.05a)$ from the rod center.  The $\alpha$ and $\beta$ modes are bands 8 and 9 at $\bm k=(0.17,0.11)\,2\pi/a$.  (b) Distribution in the parameter space of $F^{xy}_{\beta\alpha}/|\mathbf{A}_{\beta\alpha}|^2$, which according to Eq.~\eqref{eq:gammasq} governs the clockwise-to-counterclockwise transition rate contrast ratio.  The parametric loop, with $\delta\lambda = 0.05$, is shown inset.  (c,d) Plots of $P_\beta$ versus $t$, from two-mode MB-CMT (lines) and FDTD (circles), for counterclockwise and clockwise on-resonant modulation loops.}
\label{fig:geom}
\end{figure}

\textit{2D parametric geometry.}---Thus far, we have modulated the PhC in one parametric dimension, the rod permittivity, but the MB-CMT extends to multi-dimensional parameter spaces \cite{Kolodrubetz2017}.  For example, let the PhC be parametrized by a $d$-dimensional real vector $\bm{\lambda}$, with eigenmodes $\{|u_\mu^{\bm\lambda}\rangle\}$ and eigenfrequencies $\{\omega_\mu^{\bm\lambda}\}$.  If the modulations form a smooth curve $\bm{\lambda}(t)$, Eq.~\eqref{eq:moving} gives
\begin{align}
  K_{\mu\nu}(t) &=  \mathbf{A}_{\mu\nu}(\lambda) \cdot \frac{d\bm{\lambda}}{dt}
  \; e^{i[\Phi_\mu(t)-\Phi_\nu(t)]},
  \label{eq:K_geom} \\
  \mathbf{A}_{\mu\nu}(\lambda) &\equiv -i \langle v_\mu^{\bm\lambda}|\nabla_\lambda
|u_\nu^{\bm\lambda}\rangle = \big(A^x_{\mu\nu}, A^y_{\mu\nu}\big).
\label{eq:A-parameter}
\end{align}
Let us take $d = 2$, and choose a small circular loop $\bm{\lambda}(t) = \bm{\lambda}_0 + \delta\lambda (\cos\Od t, \pm \sin\Od t)$ with $\Od = \Delta_{\beta\alpha}$.  We apply Eq.~\eqref{eq:Cdef}, splitting out the averaged dynamical phases.  If the loop is small and encloses no singularities, we can ignore the micromotion ($\theta_{\alpha,\beta} \approx 0$) and take $\mathbf{A}_{\mu\nu}(\bm\lambda) \approx \mathbf{A}_{\mu\nu}(\bm{\lambda}_0)$.  Then Eq.~\eqref{eq:fourier} for $p=1$ becomes
\begin{align}
  \mathcal{C}^{(1)}_{\beta\alpha} &\approx \frac{1}{T}\;
  \mathbf{A}_{\beta\alpha}(\lambda_0) \cdot
  \int_0^T \frac{d{\bm\lambda}}{dt}\, e^{i\Od t}\;dt \\
  &= \frac{\Omega_d \delta \lambda}{2i} \,
  \left[A^x_{\beta\alpha}(\lambda_0)
  \pm i A^y_{\beta\alpha}(\lambda_0) \right].
  \label{eq:K1loop}
\end{align}
Hence, by Eq.~\eqref{eq:rabi}, the squared transition rate is
\begin{align}
  \gamma^2 \approx \gamma_1^2 &= \frac{\bar{\omega}_{\alpha}}{\bar{\omega}_{\beta}}
  \frac{\Od^2\delta\lambda^2}{4}
  \left(\big|\mathbf{A}_{\beta\alpha}(\bm{\lambda}_0)\big|^2
  \pm F_{\beta\alpha}^{xy} \right),  \label{eq:gammasq} \\
  F_{\beta\alpha}^{xy} &=
  -2 \mathrm{Im} \left[(A^x_{\beta\alpha})^* A^y_{\beta\alpha}\right].
  \label{eq:curvature}
\end{align}
The transition rate thus depends on the loop direction.  The difference is determined by $F_{\beta\alpha}^{xy}$, which is derived from the geometric tensor and describes the contribution of band $\beta$ to the $\bm{\lambda}$-space Berry curvature of band $\alpha$ \cite{SM}.  This is reminiscent of previous probes of quantum geometry in condensed-matter and qubit systems, based on measurements of circular dichroism or quantized Rabi response under looped driving protocols \cite{Ozawa2018, Tran2017, Tran2018, Yu2020}.

We test the scheme using the modified PhC shown in Fig.~\ref{fig:geom}(a).  Each rod is now replaced by a core--shell structure, and the core and shell permittivities serve as independent modulation parameters.  The preceding analysis sets some key design rules: by Eq.~\eqref{eq:curvature}, $F^{xy}_{\beta\alpha}$ is nonzero only if $A^x_{\beta\alpha}$ and $A^y_{\beta\alpha}$ have different phases, and the required phase difference vanishes when the modes can be chosen real.  This happens at high-symmetry momentum points, or at other $\mathbf{k}$ if the PhC combines time-reversal and inversion symmetries.  We thus place each core off-center and work with Bloch modes at a generic $\mathbf{k}=(0.17,0.11)\cdot2\pi/a$ \cite{SM}.  Fig.~\ref{fig:geom}(b) shows the parametric map of $\chi \equiv F^{xy}_{\beta\alpha}/|\mathbf{A}_{\beta\alpha}|^2$, which by Eq.~\eqref{eq:gammasq} sets the relative contrast between drive orientations \cite{Spreeuw1990}.  We set $\bm\lambda_0=(5.88,8.42)$ (where $\chi \approx 0.999$) and $\delta\lambda=0.05$.  As shown in Fig.~\ref{fig:geom}(c,d), the two-mode MB-CMT matches FDTD closely, and counterclockwise driving gives a much faster transition.  Eq.~\eqref{eq:gammasq} predicts complete mode conversion at $t=\pi/2\gamma = 146T$ (counterclockwise) and $5590T$ (clockwise), versus $147T$ and $5510T$ from FDTD.

In conclusion, we have shown that a moving-basis CMT can produce very accurate descriptions of mode-conversion in time-modulated PhCs, even at the two-mode level.  The essential reason is that the theory accounts for how the modulation changes the eigenfrequencies as well as the basis modes (via the interband geometric connection \cite{Berry1984, Gritsev2012, Morimoto2016, deJuan2017, Kolodrubetz2017, Ozawa2018, Ahn2022}).  This can be regarded as a resummation or dressing of the modes, which keeps the theory predictive even after truncating to only two (source and target) modes; in a conventional fixed-basis CMT, such modal distortions must be accounted for by mixing with many spectator modes.  Our work opens new possibilities for exploiting quantum geometry as a resource for controlling photonic modes, and conversely for photonic crystals to become a customizable platform for exploring such effects, bypassing the limitations of solid-state materials.  Some of the examples we have presented, such as the demonstration of strong subharmonic mode conversion in appropriately-designed PhCs, are phenomenologically striking and deserve follow-up studies, possibly leading toward device applications such as on-chip isolators.  The moving-basis CMT might also be usefully incorporated into inverse design procedures \cite{Molesky2018, Kroker2024}.  Finally, we note that the MB-CMT framework can be used to study other driving protocols, including driving in $\mathbf{k}$-space, in high-dimensional parameter spaces, or along more complex trajectories.

This work was supported by the Singapore National Research Foundation (NRF) under Competitive Research Program (CRP) No.~NRF-CRP29-2022-0003 and the NRF Investigatorship NRF-NRFI08-2022-0001.  D.R.N.~acknowledges support from the Nanyang Technological University Research Scholarship.

\clearpage

\begin{widetext}
\makeatletter
\makeatletter
\renewcommand{\theequation}{S\arabic{equation}}
\renewcommand{\thesection}{S\arabic{section}}
\renewcommand{\thefigure}{S\@arabic\c@figure}
\renewcommand{\thetable}{S\@arabic\c@table}
\renewcommand{\theHequation}{S\arabic{equation}}
\renewcommand{\theHfigure}{S\arabic{figure}}
\renewcommand{\theHtable}{S\arabic{table}}
\makeatother
\setcounter{section}{0}
\setcounter{figure}{0}
\setcounter{table}{0}

\begin{center}
{\large\bf Supplemental Materials for\\[2pt]
``Geometric Connection Induced Photonic Transitions''}\\[6pt]
Divij Ramesh Nalge, Justin C.~W. Song, and Y.~D. Chong
\end{center}

\section{Derivation of Moving-Basis Coupled Mode Theory}
\label{sec:maxwell}

\subsection{Field equations and eigenmodes}

Here, we present the full derivation of the moving-basis coupled-mode theory (MB-CMT).  We begin by putting Maxwell's equations into Schr\"odinger form \cite{RaghuHaldane2008}.  Let us assume the transverse magnetic (TM) polarization with 2D spatial dimensions $x$ and $y$; for $c=\varepsilon_0=\mu_0=1$ and nonmagnetic media ($\mu = 1$), Maxwell's equations reduce to
\begin{align}
  \partial_tD_z&=\partial_xH_y-\partial_yH_x, \\
  \partial_tB_x &=-\partial_yE_z \\
  \partial_tB_y &=\partial_xE_z,
\end{align}
with $D_z(\mathbf{r},t)=\varepsilon(\mathbf{r},t)\, E_z(\mathbf{r},t)$.  We also assume the dielectric function $\varepsilon$ is real.  The above equations take the form
\begin{equation}
  i\partial_t|\Psi\rangle = L(t)|\Psi\rangle, \qquad
  |\Psi\rangle \equiv \begin{pmatrix}D_z\\B_x\\B_y \end{pmatrix},
  \label{eq:si_maxwell}
\end{equation}
where
\begin{equation}
L(\mathbf{r},t)=iJW(\mathbf{r},t),\qquad
W(\mathbf{r},t)=\begin{pmatrix}\varepsilon^{-1}(\mathbf{r},t)&0&0\\0&1&0\\0&0&1\end{pmatrix},\qquad
J=\begin{pmatrix}0&-\partial_y&\partial_x\\-\partial_y&0&0\\\partial_x&0&0\end{pmatrix}.
\label{eq:L}
\end{equation}
With periodic (or Bloch-periodic) boundary conditions, $J^\dagger=-J$, so $WL=iWJW$ is Hermitian. Hence, $L$ is self-adjoint in the energy inner product \cite{Joannopoulos2008}
\begin{equation}
\langle\Psi_1|W|\Psi_2\rangle=\int d^2r\,\big(\varepsilon E^*_{z1}E_{z2}+\mathbf H_1^*\cdot\mathbf H_2\big).
\label{eq:energy}
\end{equation}

Let $|u_\mu^+(t)\rangle$ be an instantaneous eigenmode of $L$ with positive real eigenvalue:
\begin{equation}
  L(t)|u_\mu^+(t)\rangle = \omega_\mu(t)\, |u_\mu^+(t)\rangle,
  \quad \omega_{\mu}(t)\in\mathbb{R}^+.
  \label{eq:umuplus_def}
\end{equation}
Since $J$ and $W$ are real, $L=iJW$ satisfies $L^*=-L$, so conjugating Eq.~\eqref{eq:umuplus_def} gives another solution with negative frequency:
\begin{equation}
L|u^\sigma_\mu\rangle=\sigma\omega_\mu|u^\sigma_\mu\rangle,\qquad |u^-_\mu\rangle\equiv|u^+_\mu\rangle^*,\qquad \sigma=\pm.
\label{eq:branches}
\end{equation}
We normalize these eigenmodes to unit energy,
\begin{equation}
  \langle u_\mu^\sigma|W|u_\mu^\sigma\rangle=1,
  \label{eq:normalization}
\end{equation}
and then define the dual modes
\begin{equation}
  \langle v_\mu^\sigma|\equiv\langle u_\mu^\sigma|W,
  \label{eq:dual}
\end{equation}
so that
\begin{equation}
  \langle v_\mu^\sigma|u_\nu^{\rho}\rangle=\delta_{\mu\nu} \, \delta_{\sigma\rho}.
  \label{eq:vuorthog}
\end{equation}
Note that the positive- and negative-frequency branches have different eigenvalues, and so must be orthogonal in the energy inner product.  It also follows from \eqref{eq:dual} and \eqref{eq:vuorthog} that
\begin{equation}
  \langle v^\sigma_\mu|L=\sigma\omega_\mu\langle v^\sigma_\mu|.
\end{equation}

\subsection{Coupled-mode formalism}

We now expand the field in terms of coupled modes:
\begin{equation}
  |\Psi(t)\rangle \approx
  \sum_\mu\sum_{\sigma=\pm}a^\sigma_\mu(t)\,|u^\sigma_\mu(t)\rangle.
\label{eq:ansatz2}
\end{equation}
The sum over $\mu$ is taken over the source mode $\alpha$, target mode $\beta$, and any number of additional spectator modes.  Note that a real field should satisfy $a^-_\mu=(a^+_\mu)^*$, and that the normalization \eqref{eq:normalization} means $|a_\mu|^2$ is the electromagnetic energy in mode $\mu$.  Inserting Eq.~(\ref{eq:ansatz2}) into Eq.~\eqref{eq:si_maxwell}, and projecting with $\langle v^\sigma_\mu|$, gives
\begin{equation}
  i\dot a^\sigma_\mu+i\sum_{\nu\rho}\langle v^\sigma_\mu|\partial_tu^\rho_\nu\rangle\,a^\rho_\nu=\sigma\omega_\mu a^\sigma_\mu.
\end{equation}
The substitution $a^\sigma_\mu=b^\sigma_\mu e^{-i\sigma\Phi_\mu}$, with $\Phi_\mu(t)=\int_0^t\omega_\mu(t')\,dt'$, removes the right-hand side, and we end up with
\begin{align}
  i\dot b^\sigma_\mu &= \sum_{\nu\rho}K^{\sigma\rho}_{\mu\nu}\,b^\rho_\nu,
  \label{eq:cmt2} \\
  K^{\sigma\rho}_{\mu\nu} &=\mathcal A^{\sigma\rho}_{\mu\nu}\, e^{i(\sigma\Phi_\mu-\rho\Phi_\nu)}, \quad
  \mathcal A^{\sigma\rho}_{\mu\nu}
  = -i\langle v^\sigma_\mu|\partial_t|u^\rho_\nu\rangle.
\end{align}
Aside from the truncation of the sum over $\nu$, no approximation has been made.

Let us treat the off-diagonal and diagonal elements of $K$ separately:

\begin{itemize}
\item \underline{\textit{Off-diagonal terms}}---For $(\mu,\sigma)\neq(\nu,\rho)$, differentiating Eq.~(\ref{eq:branches}) for $u^\rho_\nu$ in time and projecting with $\langle v^\sigma_\mu|$ gives
\begin{equation}
  \langle v^\sigma_\mu|\dot L|u^\rho_\nu\rangle=(\rho\omega_\nu-\sigma\omega_\mu)\langle v^\sigma_\mu|\partial_t|u^\rho_\nu\rangle.
  \label{eq:Ldotelt}
\end{equation}
From Eq.~\eqref{eq:L}, we get $\dot L=iJ\dot W=LW^{-1}\dot W$.   Moreover, $\dot W_{11}=-\dot\varepsilon/\varepsilon^2$, with all other elements of $W$ being independent of time.  Thus, the left side of Eq.~\eqref{eq:Ldotelt} reduces to
\begin{equation}
  \langle v^\sigma_\mu|\dot L|u^\rho_\nu\rangle
  =-\sigma\omega_\mu\int d^2r\,\dot\varepsilon\,E^{\sigma*}_\mu E^\rho_\nu.
\end{equation}
Eq.~\eqref{eq:Ldotelt} now becomes
\begin{equation}
  \mathcal A^{\sigma\rho}_{\mu\nu}
  = - i \langle v_\mu^\sigma|\partial_t | u_\nu^\rho\rangle
  =\frac{i\sigma\omega_\mu}{\rho\omega_\nu-\sigma\omega_\mu} \;
  \int d^2r\,\dot\varepsilon\,E^{\sigma*}_\mu E^\rho_\nu.
\label{eq:A2}
\end{equation}
For positive-frequency modes, $\sigma=\rho=+$, this reduces to Eq.~(7) of the main text.  Note that this result is manifestly gauge covariant, since it only involves the instantaneous eigenfunctions and $\dot\varepsilon$, not the derivatives of the eigenfunctions.  Moreover, by taking the complex conjugate of Eq.~\eqref{eq:A2} and exchanging the labels, we get
\begin{equation}
  \mathcal A^{\rho\sigma}_{\nu\mu}=\sigma\rho\,\frac{\omega_\nu}{\omega_\mu}
  \left(\mathcal A^{\sigma\rho}_{\mu\nu}\right)^*.
  \label{eq:recip}
\end{equation}
Henceforth, as well as throughout the main text, we ignore the negative-frequency modes.  This is justified in the usual way using the rotating-wave approximation \cite{Scully1997}.  Moreover, from the viewpoint of the coupled-mode equations, we can argue in the following way that the couplings between the positive- and negative-frequency sectors should be negligible.  Using Eq.~\eqref{eq:A2}, we can show that
\begin{equation}
\frac{|\mathcal A^{+-}_{\beta\alpha}|}{|\mathcal A^{++}_{\beta\alpha}|}
=\frac{\omega_\beta-\omega_\alpha}{\omega_\beta+\omega_\alpha}\,
\frac{\displaystyle\left|\int d^2r\;\dot\varepsilon\,E^*_\beta E^*_\alpha\right|}{\displaystyle\left|\int d^2r\;\dot\varepsilon\,E^*_\beta E_\alpha\right|}.
\label{eq:pairratio}
\end{equation}
On the right-hand side, the first factor is $\ll 1$ in the regime of interest (i.e., interband spacings very small relative to the operating frequency).  As for the second factor, we can write the basis modes as Bloch states $E_{\mu} = u_{\mu}(\mathbf{r}) \, \exp(i\mathbf{k}_\mu\cdot\mathbf{r})$ where $u_\mu(\mathbf{r})$ is periodic.  Let the spatial modulation be matched to the source and target modes, with wave-vector $\Delta \mathbf{k} = \mathbf{k}_\beta - \mathbf{k}_\alpha$; thus,
\begin{equation}
  \dot\varepsilon(\mathbf{r},t) = \Big(f(t)\,e^{i\Delta \mathbf{k}\cdot\mathbf{r}} + \mathrm{c.c.}\Big) + O(\delta\varepsilon^2), \;\;\;
  \mathrm{where}\;\;
  \Delta \mathbf{k} \equiv \mathbf{k}_\beta - \mathbf{k}_\alpha,
\end{equation}
for some $f \sim O(\delta\varepsilon)$.  Therefore,
\begin{equation}
  \frac{\displaystyle\left|\int d^2r\;\dot\varepsilon\,E^*_\beta E^*_\alpha\right|}{\displaystyle\left|\int d^2r\;\dot\varepsilon\,E^*_\beta E_\alpha\right|}
  =
  \frac{\displaystyle\left|f(t)\,
    \int d^2r\;u^*_\beta u^*_\alpha e^{-2i\mathbf{k}_\alpha\cdot\mathbf{r}}
    + f^*(t) \int d^2r\;u^*_\beta u^*_\alpha e^{-2i\mathbf{k}_\beta\cdot\mathbf{r}}
    + O(\delta\varepsilon^2) \right|}
  {\displaystyle\left|
    f(t) \int d^2r\; u^*_\beta u_\alpha
    + f^*(t) \int d^2r\; u^*_\beta u_\alpha \, e^{-2i\Delta\mathbf{k}\cdot\mathbf{r}}
    + O(\delta\varepsilon^2) \right|}.
  \label{eq:eltratio}
\end{equation}
If neither $\mathbf{k}_\alpha$ nor $\mathbf{k}_\beta$ is a reciprocal lattice vector, each of the first two terms in the numerator is suppressed by spatial averaging after taking the integral over a commensurate cell, so the numerator is $O(\delta\varepsilon^2)$; otherwise, the numerator is $O(\delta\varepsilon)$.  The denominator, meanwhile, is generically $O(\delta\varepsilon)$.  Hence, the overall ratio is $O(\delta\varepsilon)$ or $O(1)$; returning to Eq.~\eqref{eq:pairratio}, we expect it to be $\ll 1$.  We have also explicitly verified this numerically: in all the examples given in the main text, Eq.~\eqref{eq:pairratio} evaluates to $\lesssim 10^{-3}$.

\item \underline{\textit{Diagonal terms}}---Differentiating Eq.~\eqref{eq:normalization} gives
\begin{align}
  2\,{\rm Re}\langle v^\sigma_\mu|\partial_t |u^\sigma_\mu\rangle
  &=-\langle u^\sigma_\mu|\dot W|u^\sigma_\mu\rangle, \\
  \dot\omega_\mu &=\omega_\mu\langle u^\sigma_\mu|\dot W|u^\sigma_\mu\rangle
\end{align}
Hence,
\begin{equation}
  \mathcal A^{\sigma\sigma}_{\mu\mu}=i\dot\omega_\mu/2\omega_\mu+{\rm Im}\langle v^\sigma_\mu|\partial_t|u^\sigma_\mu\rangle.
\end{equation}
The second term is fixed by the phase convention; we pick the usual parallel transport convention, so that it vanishes. The remaining first term tends to be small compared to the off-diagonal terms.  To see why, note that $\dot W_{11}=-\dot\varepsilon/\varepsilon^2$ and $\dot\omega_\mu=-\omega_\mu\int d^2r\,\dot\varepsilon\,|E_\mu|^2$, and compare with Eq.~\eqref{eq:A2} for $\sigma=\rho=+$ and $\mu \in \{\alpha,\beta\}$:
\begin{equation}
  \frac{|\dot\omega_\mu/2\omega_\mu|}{|\mathcal A_{\beta\alpha}|}
  = \frac{\omega_\beta - \omega_\alpha}{2\omega_\beta} \;
  \frac{\big|\int d^2r\,\dot\varepsilon\,|E_\mu|^2\big|}{\big|\int d^2r\,\dot\varepsilon\,E^*_\beta E_\alpha\big|} .
  \label{eq:diagratio}
\end{equation}
On the right-hand side, the first factor is $\ll 1$ for the same reason as in Eq.~\eqref{eq:pairratio}, and the second factor can also be handled in a manner similar to what we did for Eq.~\eqref{eq:eltratio}.  Hence, we expect \eqref{eq:diagratio} to be $\ll 1$.  We have also verified this numerically: upon including the diagonal term \eqref{eq:A2} in the MB-CMT calculations, we obtain negligible difference in the results for all the examples presented in this work.
\end{itemize}

\section{From moving-basis to fixed-basis CMT}
\label{sec:fb}

In this section, we derive the fixed-basis coupled-mode theory (FB-CMT) from the MB-CMT.  Start by considering two positive-frequency modes $\alpha$ and $\beta$, with instantaneous eigenfrequencies $\omega_\beta(t) > \omega_\alpha(t)$.  For ease of presentation, we will omit spectator modes.  In the MB-CMT, Eqs.~(5)--(7) of the main text can be written as
\begin{align}
  i\dot b_\beta &=
  \mathcal{A}_{\beta\alpha}(t) e^{i[\Phi_\beta(t)-\Phi_\alpha(t)]} \, b_\alpha(t),
  \label{eq:mcmt2} \\
  \mathcal{A}_{\beta\alpha}(t) &\equiv
  - i \langle v_\beta|\partial_t | u_\alpha\rangle.
  \label{eq:Abetaalpha}
\end{align}
Moreover, using Eq.~\eqref{eq:Ldotelt} and \eqref{eq:L},
\begin{align}
  \langle v_\beta|\dot L|u_\alpha\rangle
  = \langle v_\beta|LW^{-1}\dot W|u_\alpha\rangle
  = (\omega_\alpha-\omega_\beta)\langle v_\beta|\partial_t|u_\alpha\rangle.
  \label{Ldotelt2}
\end{align}
Since $\langle v_\beta|L=\omega_\beta\langle v_\beta|$ and
$\langle v_\beta|W^{-1}=\langle u_\beta|$, Eq.~\eqref{eq:Abetaalpha} reduces to
\begin{equation}
  \mathcal{A}_{\beta\alpha}(t)
  = \frac{i\omega_\beta(t)}{\omega_\beta(t)-\omega_\alpha(t)}
  \,\langle u_\beta(t)|\dot W(t)|u_\alpha(t)\rangle.
  \label{eq:A_Wdot}
\end{equation}

We now replace the instantaneous eigenfunctions and eigenfrequencies with their static counterparts, $|u_\mu\rangle\rightarrow|\tilde u_\mu\rangle$ and $\omega_\mu\rightarrow\tilde\omega_\mu$. Let $W_b$ denote $W$
evaluated with the unmodulated dielectric function $\varepsilon_b(\mathbf r)$. Since the static modes and $W_b$ do not depend on time,
\begin{equation}
  \mathcal{A}_{\beta\alpha}(t)
  \approx \frac{i\tilde\omega_\beta}{\tilde\Delta_{\beta\alpha}}\,
  \langle\tilde u_\beta|\dot W|\tilde u_\alpha\rangle
  =\frac{i}{\tilde\Delta_{\beta\alpha}}\,\frac{d\tilde C^{\rm{exact}}_{\beta\alpha}}{dt},
  \label{eq:A_exact}
\end{equation}
where $\tilde\Delta_{\beta\alpha}\equiv\tilde\omega_\beta-\tilde\omega_\alpha$, and we have defined
\begin{align}
  \tilde{C}^{\mathrm{exact}}_{\beta\alpha} &\equiv
  \tilde\omega_\beta \;
  \langle\tilde u_\beta|\Big(W(t)-W_b\Big)|\tilde u_\alpha\rangle \\
  &= \tilde\omega_\beta\int d^2r\;\varepsilon_b^2(\mathbf{r})\,
  \left[\frac1{\varepsilon(\mathbf r,t)}-\frac1{\varepsilon_b}\right]
  \tilde E^*_\beta (\mathbf{r})\, \tilde E_\alpha(\mathbf{r}),
  \label{eq:Cexact}
\end{align}
where $\varepsilon_b(\mathbf{r})$ is the static background dielectric function.  If the dielectric modulation function $\delta\varepsilon(\mathbf r,t)=\varepsilon(\mathbf r,t)-\varepsilon_b(\mathbf r)$ is small, we can further simplify this into
\begin{align}
  \tilde C_{\beta\alpha}(t) = -\tilde\omega_\beta\int d^2r\;
  \delta\varepsilon(\mathbf r,t)\,\tilde E^*_\beta(\mathbf r)\tilde E_\alpha(\mathbf r).
  \label{eq:Ctilde_static}
\end{align}
This first-order expression is the linearized coupling used in Winn \textit{et al.}'s formulation of CMT \cite{Winn1999}.

Let us substitute Eq.~\eqref{eq:Ctilde_static} into Eqs.~\eqref{eq:A_exact} and then \eqref{eq:mcmt2}, as well as taking $\Phi_\mu(t) \approx \tilde{\omega}_{\mu}\, t$.  This yields
\begin{equation}
  i\dot b_\beta \;\approx\;
  i \tilde{\Delta}_{\beta\alpha}^{-1}
  \frac{d\tilde{C}_{\beta\alpha}}{dt}
  e^{i\tilde{\Delta}_{\beta\alpha}\, t} \, b_\alpha(t).
  \label{eq:fb1}
\end{equation}

So far, the amplitudes $b_\mu$ are still defined with respect to the instantaneous modes, and we need convert them to the FB-CMT amplitudes $\tilde b_\beta$, which are defined with respect to the static modes.  In doing so, we must account for the fact that each instantaneous eigenmode is a mix of static modes:
\begin{align}
  |u_\alpha(t)\rangle = |\tilde{u}_\alpha\rangle
  + f_{\alpha\beta}(t)\,|\tilde{u}_{\beta}\rangle + \cdots
  \label{eq:ualpha} \\
  |u_\beta(t)\rangle = |\tilde{u}_\beta\rangle
  + f_{\beta\alpha}(t)\,|\tilde{u}_{\alpha}\rangle + \cdots
\end{align}
Let us work with Eq.~\eqref{eq:ualpha}.  Plugging this into the definition of $\mathcal{A}_{\beta\alpha}(t)$ in Eq.~\eqref{eq:Abetaalpha}, we get
\begin{equation}
  \mathcal{A}_{\beta\alpha}(t) \approx -i \frac{df_{\alpha\beta}}{dt}.
\end{equation}
Hence, comparing this to Eq.~\eqref{eq:A_exact},
\begin{align}
  \frac{d f_{\alpha\beta}}{dt} &\approx
  - \tilde{\Delta}_{\beta\alpha}^{-1} \frac{d \tilde{C}_{\beta\alpha}}{dt}
  \;\;\;\Rightarrow\;\;
  f_{\alpha\beta} \approx
  - \frac{\tilde{C}_{\beta\alpha}}{\tilde{\Delta}_{\beta\alpha}}.
  \label{eq:finteg}
\end{align}
Note that the integration constant in Eq.~\eqref{eq:finteg} should be zero since $f_{\alpha\beta} = 0$ when the modulation vanishes.  Putting this into the coupled-mode ansatz,
\begin{align}
  \begin{aligned}
  |\Psi(t)\rangle &\approx \;\;\;
  b_\alpha e^{-i\tilde{\omega}_\alpha t} \left(|\tilde{u}_\alpha\rangle
  + f_{\alpha\beta} |\tilde{u}_\beta\rangle + \cdots \right) \\
  &\;\;\; + b_\beta\, e^{-i\tilde{\omega}_\beta t} \left(|\tilde{u}_\beta\rangle
  + f_{\beta\alpha} |\tilde{u}_\alpha\rangle + \cdots \right) \;\;\;
  \overset{?}{\approx} \;\;
  \tilde{b}_\alpha e^{-i\tilde{\omega}_\alpha t} |\tilde{u}_\alpha\rangle
  + \tilde{b}_\beta e^{-i\tilde{\omega}_\beta t} |\tilde{u}_\beta\rangle.
  \end{aligned}
\end{align}
Applying $\langle \tilde{v}_\beta|$ to both sides and using Eq.~\eqref{eq:finteg}, we obtain, to lowest order in the modulation $\tilde{C}$,
\begin{align}
  \tilde{b}_\beta \approx
  b_\beta - \frac{\tilde{C}_{\beta\alpha}}{\tilde{\Delta}_{\beta\alpha}} e^{i\tilde{\Delta}_{\beta\alpha} t} b_\alpha.
  \label{eq:basis}
\end{align}
Plugging this into the coupled-mode equation \eqref{eq:fb1}, and again truncating to lowest order in $\tilde{C}$, we obtain
\begin{align}
  i \left(\dot{\tilde{b}}_\beta
  + \frac{\dot{\tilde{C}}_{\beta\alpha}}{\tilde{\Delta}_{\beta\alpha}}
  e^{i\tilde{\Delta}_{\beta\alpha}t} \tilde{b}_\alpha
  + i \tilde{C}_{\beta\alpha} e^{i\tilde{\Delta}_{\beta\alpha}t} \tilde{b}_\alpha
  \right)
  \approx
  \frac{i\dot{\tilde{C}}_{\beta\alpha}}{\tilde{\Delta}_{\beta\alpha}}
  e^{i\tilde{\Delta}_{\beta\alpha}\, t} \, \tilde{b}_\alpha(t).
\end{align}
Note that on the left-hand side, we have dropped the $\dot{\tilde{b}}_\alpha$ term since it is $O(\tilde C)$.  Cancelling the identical $\dot{\tilde{C}}_{\beta\alpha}$ terms,
\begin{align}
  i\dot{\tilde{b}}_\beta
  \approx \tilde{C}_{\beta\alpha} e^{i\tilde{\Delta}_{\beta\alpha}t} \tilde{b}_\alpha.
  \label{eq:fb2}
\end{align}
This leads to Eqs.~(10)--(11) in the main text.

If we use the non-linearized couplings \eqref{eq:Cexact}, then FB-CMT is exact when \textit{all} modes are included (i.e., using a complete basis), and the same is true for MB-CMT.  As we have emphasized, however, a key purpose of CMT is to model a photonic system faithfully using a small, severely truncated basis; this is what distinguishes it from simply solving the full-wave Maxwell equations numerically.  As we argue in the main text, the basis truncation affects FB-CMT and MB-CMT very differently, with the latter continuing to perform well under many scenarios even with only two (moving) basis modes.

One way to think about the difference is that the FB-CMT captures modal distortions through explicit multi-step processes mediated by spectator modes. In the MB-CMT, however, these distortions are partially folded into the instantaneous frequencies and geometric connection.  To see this mathematically, let us take
\begin{equation}
  |u_\mu\rangle = |\tilde u_\mu\rangle+\sum_{\nu\neq\mu}\xi_{\mu\nu}|\tilde u_\nu\rangle.
\end{equation}
Applying $L(t)$ and projecting onto $\langle\tilde v_\nu|$, we obtain
\begin{align}
  \xi_{\mu\nu} &= \underbrace{-\frac{\tilde{C}^{\rm}_{\nu\mu}}{\tilde\Delta_{\nu\mu}}}_{\xi^{(1)}_{\mu\nu}}
  +\underbrace{\sum_{\tau\neq\mu}\frac{\tilde{C}^{\rm}_{\nu\tau}\,\tilde{C}^{\rm}_{\tau\mu}}{(\tilde\omega_\mu-\tilde\omega_\nu)(\tilde\omega_\mu-\tilde\omega_\tau)}
  -\frac{\tilde{C}^{\rm}_{\mu\mu}\,\tilde{C}^{\rm}_{\nu\mu}}{(\tilde\omega_\mu-\tilde\omega_\nu)^2}}_{\xi^{(2)}_{\mu\nu}}
  +O(\delta\varepsilon^3),
  \label{eq:dressing} \\
  \omega_\mu(t) &= \tilde\omega_\mu+\tilde{C}^{\rm}_{\mu\mu}(t)
  +\sum_{\nu\neq\mu}\frac{\tilde{C}^{\rm}_{\mu\nu}(t)\,\tilde{C}^{\rm}_{\nu\mu}(t)}{\tilde\omega_\mu-\tilde\omega_\nu}
  +O(\delta\varepsilon^3).
  \label{eq:omega2}
\end{align}

This explicitly demonstrates that each instantaneous mode contains a mix of other bands, directly at first order and through an
intermediate band $\nu$ at second order.  This motivates the interpretation, given in the conclusion in the main text, that the MB-CMT can be viewed as a resummation of contributions from spectator modes.

Figure~\ref{fig:agree}(a) shows an explicit example of the efficacy of MB-CMT compared to FB-CMT under truncation.  Here, we use the transition corresponding to Fig.~1(e) in the main text, for which the MB-CMT has been shown to agree very closely with full-wave simulation results.  Alongside the MB-CMT results, we plot the FB-CMT results with and without linearization, and using different numbers of spectator modes.  The two-mode FB-CMT entirely fails to capture the inhibition of the transition when using the linearized expression \eqref{eq:Ctilde_static}.  Upon using non-linearized expression \eqref{eq:Cexact}, it starts to show the inhibition but remains quantitatively incorrect.  Only with many spectator modes ($\ge 8$) does the FB-CMT start to approach the two-mode MB-CMT (and full-wave) results.

\begin{figure*}
\includegraphics[width=0.75\textwidth]{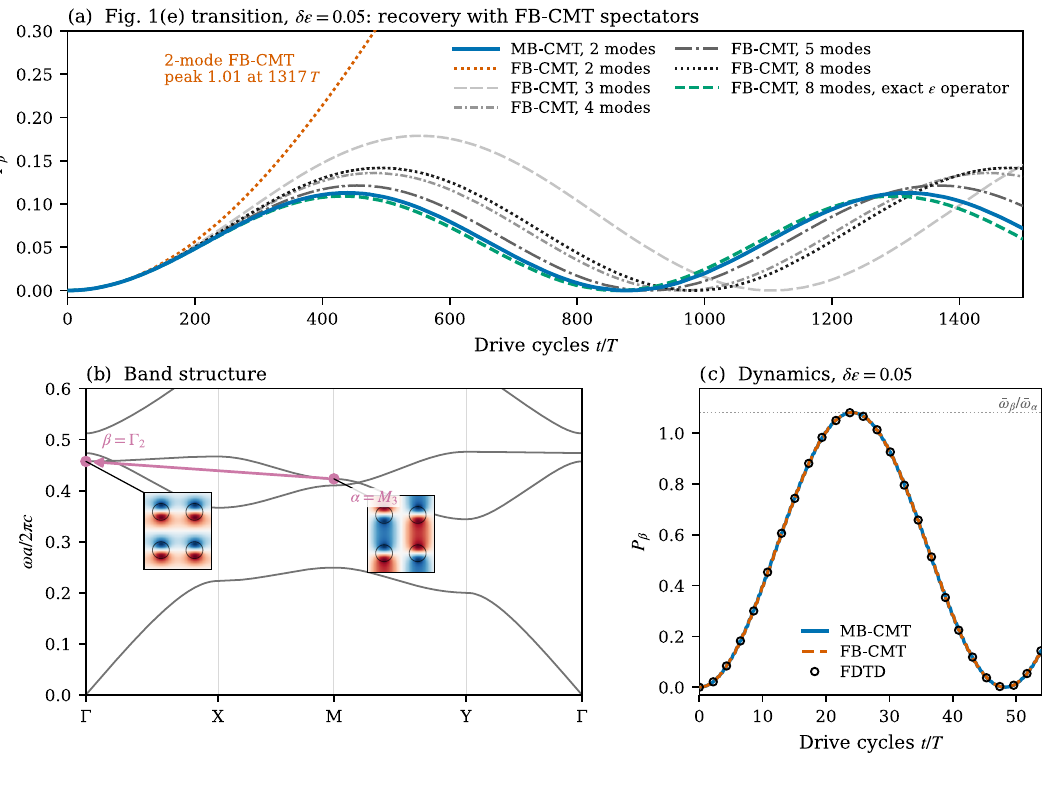}
\caption{(a) Plots of $P_\beta$ versus $t$ for the transition in Fig.~1(e) of the main text (with $\delta\varepsilon=0.05$), comparing two-mode MB-CMT (solid line) against FB-CMT with different numbers of spectator modes.  The orange dashes show the FB-CMT results using the linearized coupling of Eq.~\eqref{eq:Ctilde_static} (with $N = 2$); the other dotted and dashed lines show FB-CMT results using the non-linearized form \eqref{eq:Cexact} with $N=2,3,4,5,8$ static modes.  (b)--(c) An interband transition for which MB-CMT, FB-CMT and FDTD agree.  The PhC parameters and modulation protocol are the same as in Fig.~1 of the main text, but we now pick a new set of source and target modes.  (b) Bandstructure of the unmodulated PhC, with $\alpha=M_3$ and $\beta=\Gamma_2$, with $E_z$ field profiles shown inset. (c) Plot of $P_\beta$ versus $t$ obtained by two-mode MB-CMT, two-mode FB-CMT, and FDTD, for modulation amplitude $\delta\varepsilon = 0.05$.
}
\label{fig:agree}
\end{figure*}

\section{Numerical methods}
\label{sec:num}

To validate the CMT results against full-wave simulations, we use the MEEP software package \cite{Oskooi2010}, which solves Maxwell's equations numerically using the finite-difference time-domain (FDTD) algorithm \cite{Yee1966}.  We use a spatial discretization of 64 points per $a$.  For Figs.~1 and 2 of the main text, for which $\Delta\bm k$ is half a reciprocal-lattice vector, we use a computation cell of $2\times2$ lattice periods, so that the modes involved fold to $\Gamma$ under periodic boundary conditions.  For Fig.~3, we use the primitive cell with Bloch-periodic boundaries, with a nonzero Bloch wave-vector $\bm k$ as stated in the main text.  In each FDTD simulation, we initialize the field using the static $\alpha$ mode, with the magnetic field at the correct half-step phase, and update $\varepsilon(\mathbf r,t)$ at every time step.


For the CMT calculations, we derive the eigenmodes using a handmade solver for the frequency-domain Maxwell's equations (via a five-point Laplacian obtained by composing the forward- and backward-difference curls of the Yee scheme); the solver employs exactly the same spatial discretization as the FDTD simulations, so as to avoid mismatches in spatial discretization error between the different methods.

For the instantaneous eigenmodes entering into the MB-CMT, we sample the drive cycle at $\theta_n=2\pi n/N_s$, with $N_s=48$ for Figs.~1 and 2 and $N_s=96$ for Fig.~3.  Each tracked mode is matched to the eigenmode at the next sample with the largest overlap, and its phase is fixed by the discrete parallel transport prescription
\begin{equation}
  |u_\mu(\theta_n)\rangle \to \frac{|u_\mu(\theta_n)\rangle\,
  \langle u_\mu(\theta_n)|W_n|u_\mu(\theta_{n-1})\rangle}{|\langle u_\mu(\theta_n)|W_n|u_\mu(\theta_{n-1})\rangle|}.
\end{equation}
The Berry phase is obtained from the overlap of the last and first samples. The off-diagonal couplings are evaluated
from Eq.~\eqref{eq:A2} with $\dot\varepsilon=\Od\partial_\theta\varepsilon$.  We also checked for convergence by doubling $N_s$ and verifying that it does not significantly alter the CMT results.

As noted in the main text, the MB-CMT and FB-CMT methods agree with each other, and with the FDTD results, for many choices of $\alpha$ and $\beta$ pairs.  A typical example is shown in Fig.~\ref{fig:agree}(b)--(c).



\section{Rabi oscillations}
\label{sec:rabi}

In this section, we present the approximations leading up to the Rabi-type mode conversion described in Eq.~(13) of the main text.  We begin with the periodic coupling $C_{\mu\nu}(t)$ defined in Eq.~(9) of the main text, which has the same period $T$ as the modulation.  It therefore can be expressed as a Fourier series,
\begin{align}
  C_{\beta\alpha}(t) &= \sum_p\mathcal C^{(p)}_{\beta\alpha}e^{-ip\Od t}, \\
  \mathcal{C}^{(p)}_{\beta\alpha} &= \frac{1}{T} \int_0^T
  C_{\beta\alpha}(t)\, e^{ip\Od t}\;dt.
  \label{eq:si_ccoef}
\end{align}
Now consider an approximation whereby we keep only one harmonic $p$ in $C_{\beta\alpha}$, and a corresponding harmonic $-p$ in $C_{\alpha\beta}$.  Then the two-mode coupled-mode equations, Eq.~(10) of the main text, become
\begin{align}
  i\dot b_\beta  &\approx \mathcal C^{(p)}_{\beta\alpha} \,
  e^{-i\delta_pt}\,b_\alpha(t), \label{eq:rabisimp1}\\
  i\dot b_\alpha &\approx \mathcal C^{(-p)}_{\alpha\beta} \,e^{i\delta_pt}\,b_\beta(t),\\
  \delta_p &\equiv p\Od-\Delta_{\beta\alpha}. \label{eq:rabisimp3}
\end{align}
This approximation is self-consistent if we tune the driving frequency $\Omega_d$ to resonance or a subharmonic (i.e., $\delta_p \approx 0$), as every other $p'\neq p$ harmonic enters with a phase rotating at $|p-q|\Od$ or faster and averages out.  By Eq.~(\ref{eq:recip}), we have
\begin{equation}
  \mathcal C^{(-p)}_{\alpha\beta}
  = \frac{\bar\omega_\alpha}{\bar\omega_\beta}\,
  \left[\mathcal C^{(p)}_{\beta\alpha}\right]^*,
\end{equation}
up to a small periodic variation of the frequencies.

Eqs.~\eqref{eq:rabisimp1}--\eqref{eq:rabisimp3} can be solved in the usual way, starting by defining $b_{\alpha,\beta} = c_{\alpha,\beta}\exp(\pm i\delta_p t/2)$, then diagonalizing the matrix.  For the initial conditions $b_\alpha(0)=1$, $b_\beta(0) = 0$, we obtain
\begin{align}
  b_\beta(t)&=-i\, \mathcal C^{(p)}_{\beta\alpha}
  \,e^{-i\delta_pt/2}\,\frac{\sin\Omega_Rt}{\Omega_R},
  \label{eq:rabisol} \\
  \Omega_R^2&=\gamma_p^2+\frac{\delta_p^2}{4},\qquad
  \gamma_p^2 =
  \frac{\bar\omega_\alpha}{\bar\omega_\beta}\,
  \left|\mathcal C^{(p)}_{\beta\alpha}\right|^2.
\end{align}
Squaring Eq.~\eqref{eq:rabisol} then gives Eq.~(13) in the main text.  Thus, when $\delta_p = 0$, and $P_\beta\propto\sin^2(\gamma_pt)$ peaks at $\gamma_pt=\pi/2$, so
\begin{align}
  t_{\rm peak}=\frac{\pi}{2\gamma_p}=\frac{\pi}{2\left|\mathcal C^{(p)}_{\beta\alpha}\right|}\sqrt{\frac{\bar\omega_\beta}{\bar\omega_\alpha}}\;, \quad
  P_\beta^{\textrm{(peak)}} = \frac{\bar\omega_\beta}{\bar\omega_\alpha}.
  \label{eq:tpeak}
\end{align}
Note that $P_\beta$ is the energy in mode $\beta$, not a population, so it can exceed unity.



\section{Momentum-parity selection rule}
\label{sec:parity}

We saw in Fig.~2 of the main text $C_{\beta\alpha}(t)$ contains only odd harmonics.  This turns out to result from a momentum-parity selection rule tied to the transition in question.

Let $\bm R$ be a lattice vector with $\Delta\bm k\cdot\bm R=\pi$ (modulo $2\pi$). Since the modulation varies as $\cos(\Delta\bm k\cdot\mathbf r-\Od t)$, the medium at $t+T/2$ equals the medium at $t$ translated by $\bm R$. The
instantaneous spectrum therefore has period $T/2$, and each tracked mode at $t+T/2$ is the translated mode at $t$ times its translation character
\begin{equation}
  \tau_\mu=e^{i\bm k_\mu\cdot\bm R}=\pm1.
\end{equation}

In the numerator of Eq.~\eqref{eq:A2}, $\dot\varepsilon(\mathbf{r},t)$ translates in the same way, while the $E^*_\beta E_\alpha$ factor gains $s=\tau_\alpha\tau_\beta$. The micromotion phase $\theta_{\beta\alpha}$ has period
$T/2$, following the instantaneous gap. Hence,
\begin{equation}
  C_{\beta\alpha}(t+T/2)=s\,C_{\beta\alpha}(t).
\end{equation}
Using this, we rewrite the Fourier integral \eqref{eq:si_ccoef} as
\begin{equation}
\mathcal C^{(p)}_{\beta\alpha}=\frac{1+s(-1)^p}{T}\int_0^{T/2}C_{\beta\alpha}(t)\,e^{ip\Od t}\,dt .
\label{eq:parity}
\end{equation}
Modes in opposite translation sectors ($s=-1$) couple only at odd $p$, whereas modes in the same sector ($s=+1$) couple only at even $p$.  For Fig.~2 of the main text, mode $\alpha$ lies at $\Gamma$, and $\beta$ at Y, so
\begin{equation}
  \Delta\bm k=\mathbf{k}_{\textrm{Y}}-\mathbf{k}_\Gamma
  \;\; \Rightarrow\;\; s = -1.
\end{equation}
This explains why only odd orders are nonzero in this case.  For other mode choices, it is also possible to arrive at the opposite case, where even orders dominate; an example is shown in Fig.~\ref{fig:even}.


\begin{figure*}
\centering
\includegraphics[width=0.5\textwidth]{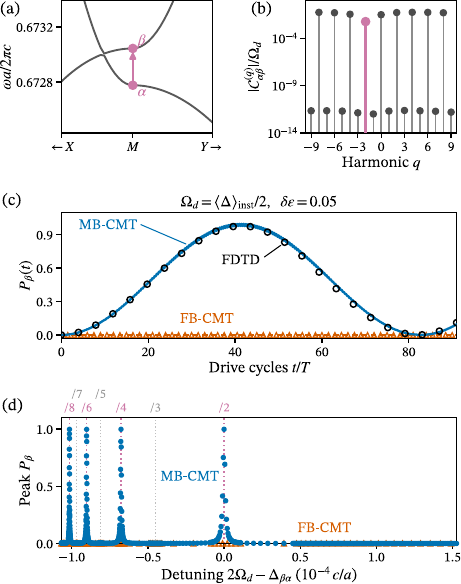}
\caption{Subharmonic transitions dominated by even subharmonics. (a) Transition between two nearly-degenerate modes at $M$ ($\alpha=M_7$, $\beta=M_8$).  In the PhC, the rod radius is $0.35a$ and the lattice is $a\times1.11a$.  The modulation wave-vector is $\Delta\mathbf k=M-\Gamma$.  The two modes lie in the same translation sector ($s=+1$), so the direct coupling vanishes. The drive
lowers the mean gap to $\Delta_{\beta\alpha}=2\Od=1.35\times10^{-4}\,c/a$. Insets: modal $E_z$ profiles. (b) $|\mathcal C^{(p)}_{\alpha\beta}|/\Od$ versus $p$ at $\Od=\Delta_{\beta\alpha}/2$, containing only even harmonics
in accordance with Eq.~\eqref{eq:parity}. (c) $P_\beta$ versus $t$ at $\Od=\Delta_{\beta\alpha}/2$ from MB-CMT (blue line), FB-CMT
(orange dashes) and FDTD (circles). (d) Peak of $P_\beta$ within 60 drive cycles versus detuning
$2\Od-\Delta_{\beta\alpha}$, from MB-CMT and FB-CMT; strong mode conversion occurs at even sub-harmonics only. In (c)--(d), $\delta\varepsilon=0.05$.}
\label{fig:even}
\end{figure*}

\section{2D loop modulation}
\label{sec:generick}

Here we explain why the 2D loop modulation protocol presented at the end of the main text (Fig.~3 and surrounding discussion) uses both a generic Bloch momentum and an off-center core.

By Eqs.~\eqref{eq:gammasq}--\eqref{eq:curvature}, the dependence of the transition rate on loop orientation is set by
\begin{equation}
  F^{xy}_{\beta\alpha}=-2\,{\rm Im}\left[(A^x_{\beta\alpha})^*A^y_{\beta\alpha}\right],
  \label{eq:sm_F}
\end{equation}
which is nonzero only if the two components of the interband connection have different complex phases.

The two drive parameters $(\lambda_x,\lambda_y)$ are the core and shell permittivities, which enter into the dielectric function
\begin{equation}
  \varepsilon(\mathbf r;\bm\lambda)=\varepsilon_{\rm air}
  +\lambda_xM_x(\mathbf r) + \lambda_yM_y(\mathbf r),
\end{equation}
where $M_x$ ($M_y$) equals 1 inside each core (shell) region and is 0 elsewhere.  Note that these $x,y$ labels do not correspond to actual spatial coordinates.  By plugging this into Eq.~\eqref{eq:A2}, and taking $d_{\lambda_i}\varepsilon=M_i$, we obtain the connections
\begin{align}
  \begin{aligned}
    A^j_{\beta\alpha}
    &= \frac{i\omega_\beta}{\omega_\alpha-\omega_\beta}\,I^j_{\beta\alpha},\\
    I^j_{\beta\alpha} &=\int_{\rm cell}d^2r\,M_j(\mathbf r)
    \,E^*_\beta(\mathbf r)E_\alpha(\mathbf r),
  \end{aligned}
  \qquad j=x,y.
  \label{eq:sm_Ij}
\end{align}
Here, $I^x_{\beta\alpha}$ and $I^y_{\beta\alpha}$ are the overlaps of the two modes inside the core and inside the shell.  The prefactor is the same for both components, so from Eq.~\eqref{eq:sm_F},
\begin{equation}
  F^{xy}_{\beta\alpha}
  =-2\left|\frac{\omega_\beta}{\omega_\alpha-\omega_\beta}\right|^2|I^x_{\beta\alpha}||I^y_{\beta\alpha}|\sin\varphi,
  \qquad
  \varphi\equiv\arg\!\big(I^y_{\beta\alpha}/I^x_{\beta\alpha}\big).
  \label{eq:sm_Foverlap}
\end{equation}
A nonzero $F^{xy}_{\beta\alpha}$ requires $\sin\varphi\neq0$: i.e., the core and shell couplings must not only be nonzero but also differ in phase. The relative phase $\varphi$ is gauge invariant, because the phase changes $E_\mu\to e^{i\zeta_\mu}E_\mu$ multiply both overlaps by the same factor $e^{i(\zeta_\alpha-\zeta_\beta)}$.

Since $\varepsilon$ is real, time reversal maps a mode at $\mathbf k$ to $E^*_{\mathbf k}=E_{-\mathbf k}$. At
$\Gamma$, X, Y and M, $-\mathbf k$ is equivalent to $\mathbf k$, so a nondegenerate mode can be chosen real. Both
overlaps in Eq.~\eqref{eq:sm_Ij} are then real, $\sin\varphi=0$, and $F^{xy}_{\beta\alpha}=0$.

On the other hand, even if we choose a generic $\mathbf{k}$ away from a high-symmetry momentum point, that may not be sufficient to give nonzero $F^{xy}_{\beta\alpha}$.  Consider inversion symmetry, $\varepsilon(-\mathbf r)=\varepsilon(\mathbf r)$.  Then
\begin{equation}
  E_{\mathbf k}(-\mathbf r)=E^*_{\mathbf k}(\mathbf r),
\end{equation}
for every $\mathbf{k}$.  Moreover, $M_j(-\mathbf r)=M_j(\mathbf r)$, so substituting $\mathbf r\to-\mathbf r$ in Eq.~\eqref{eq:sm_Ij}, over a cell centered on the rod, gives
\begin{equation}
  I^j_{\beta\alpha}=\int_{\rm cell}d^2r\,M_j(-\mathbf r)\,E^*_\beta(-\mathbf r)E_\alpha(-\mathbf r)\,
  =\int_{\rm cell}d^2r\,M_j(\mathbf r)\,E_\beta(\mathbf r)E^*_\alpha(\mathbf r)
  =\big(I^j_{\beta\alpha}\big)^*.
\end{equation}
Both overlaps are again real, and so $F^{xy}_{\beta\alpha}=0$.  Thus, to break inversion symmetry, we displace each core from the rod center in Fig.~3.

\clearpage
\end{widetext}

\begin{thebibliography}{27}
\bibitem{Joannopoulos2008} J.~D.~Joannopoulos, S.~G.~Johnson, J.~N.~Winn, and R.~D.~Meade, \textit{Photonic Crystals: Molding the Flow of Light}, 2nd ed. (Princeton University Press, 2008).

\bibitem{Winn1999} J.~N.~Winn, S.~Fan, J.~D.~Joannopoulos, and E.~P.~Ippen, Interband transitions in photonic crystals, Phys.~Rev.~B \textbf{59}, 1551 (1999).

\bibitem{Yu2009} Z.~Yu and S.~Fan, Complete optical isolation created by indirect interband photonic transitions, Nat.~Photon.~\textbf{3}, 91 (2009).

\bibitem{YuFan2010} Z.~Yu and S.~Fan, Integrated nonmagnetic optical isolators based on photonic transitions, IEEE J.~Sel.~Top.~Quantum Electron.~\textbf{16}, 459 (2010).

\bibitem{Lira2012} H.~Lira, Z.~Yu, S.~Fan, and M.~Lipson, Electrically driven nonreciprocity induced by interband photonic transition on a silicon chip, Phys.~Rev.~Lett.~\textbf{109}, 033901 (2012).

\bibitem{CastellanosMunoz2014} M.~Castellanos Mu\~noz, A.~Yu.~Petrov, L.~O'Faolain, J.~Li, T.~F.~Krauss, and M.~Eich, Optically induced indirect photonic transitions in a slow light photonic crystal waveguide, Phys.~Rev.~Lett.~\textbf{112}, 053904 (2014).

\bibitem{Hu2021} Y.~Hu, M.~Yu, D.~Zhu, N.~Sinclair, A.~Shams-Ansari, L.~Shao, J.~Holzgrafe, E.~Puma, M.~Zhang, and M.~Lon\v{c}ar, On-chip electro-optic frequency shifters and beam splitters, Nature \textbf{599}, 587 (2021).

\bibitem{HausHuang1991} H.~A.~Haus and W.~Huang, Coupled-mode theory, Proc.~IEEE \textbf{79}, 1505 (1991).

\bibitem{Yee1966} K.~S.~Yee, Numerical solution of initial boundary value problems involving Maxwell's equations in isotropic media, IEEE Trans.~Antennas Propag.~\textbf{14}, 302 (1966).

\bibitem{Oskooi2010}
  A.~F.~Oskooi, D.~Roundy, M.~Ibanescu, P.~Bermel, J.~D.~Joannopoulos, and S.~G.~Johnson, Meep: A flexible free-software package for electromagnetic simulations by the FDTD method, Comp.~Phys.~Comm.~\textbf{181}, 687 (2010).
  
\bibitem{Johnson2002} S.~G.~Johnson, P.~Bienstman, M.~A.~Skorobogatiy, M.~Ibanescu, E.~Lidorikis, and J.~D.~Joannopoulos, Adiabatic theorem and continuous coupled-mode theory for efficient taper transitions in photonic crystals, Phys.~Rev.~E \textbf{66}, 066608 (2002).

\bibitem{Minkov2018} M.~Minkov and S.~Fan, Unidirectional light transport in dynamically modulated waveguides, Phys.~Rev.~Appl.~\textbf{10}, 044028 (2018).

\bibitem{Stevens2026} A.~Stevens and C.~Caloz, Photon state evolution in arbitrary time-varying media, Phys.~Rev.~Lett.~\textbf{137}, 133601 (2026).


\bibitem{Rigolin2008} G.~Rigolin, G.~Ortiz, and V.~H.~Ponce, Beyond the quantum adiabatic approximation: Adiabatic perturbation theory, Phys.~Rev.~A \textbf{78}, 052508 (2008).

\bibitem{Weinberg2016}
  P.~Weinberg, M.~Bukov, L.~D’Alessio, A.~Polkovnikov, S.~Vajna, and M.~Kolodrubetz, Adiabatic perturbation theory and geometry of periodically-driven systems, Phys.~Rep.~\textbf{688}, 1 (2017).

\bibitem{RodriguezVega2018}
  M.~Rodriguez-Vega, M.~Lentz and B.~Seradjeh, Floquet perturbation theory: formalism and application to low-frequency limit, New~J.~Phys.~\textbf{20}, 093022 (2018).
  

\bibitem{Berry1984} M.~V.~Berry, Quantal phase factors accompanying adiabatic changes, Proc.~R.~Soc.~Lond.~A \textbf{392}, 45 (1984).

\bibitem{Onoda2006} M.~Onoda, S.~Murakami, and N.~Nagaosa, Geometrical aspects in optical wave-packet dynamics, Phys.~Rev.~E \textbf{74}, 066610 (2006).

\bibitem{RaghuHaldane2008} S.~Raghu and F.~D.~M.~Haldane, Analogs of quantum-Hall-effect edge states in photonic crystals, Phys.~Rev.~A \textbf{78}, 033834 (2008).

\bibitem{Gritsev2012} V.~Gritsev and A.~Polkovnikov, Dynamical quantum Hall effect in the parameter space, Proc.~Natl.~Acad.~Sci.~USA \textbf{109}, 6457 (2012).

\bibitem{Morimoto2016}
  T.~Morimoto and N.~Nagaosa, Topological nature of nonlinear optical effects in solids, Sci.~Adv.~\textbf{2}, e1501524 (2016). 

\bibitem{deJuan2017}
  F.~de Juan, A.~G.~Grushin, T.~Morimoto, and J.~E.~Moore, Quantized circular photogalvanic effect in Weyl semimetals, Nat.~Commun.~\textbf{8}, 15995 (2017).

\bibitem{Kolodrubetz2017} M.~Kolodrubetz, D.~Sels, P.~Mehta, and A.~Polkovnikov, Geometry and non-adiabatic response in quantum and classical systems, Phys.~Rep.~\textbf{697}, 1 (2017).

\bibitem{Ozawa2018} T.~Ozawa and N.~Goldman, Extracting the quantum metric tensor through periodic driving, Phys.~Rev.~B \textbf{97}, 201117(R) (2018).

\bibitem{Ahn2022} J.~Ahn, G.-Y.~Guo, N.~Nagaosa and A.~Vishwanath, Riemannian geometry of resonant optical responses, Nat.~Phys.~\textbf{18}, 290 (2022).


\bibitem{Gianfrate2020} A.~Gianfrate \textit{et al.}, Measurement of the quantum geometric tensor and of the anomalous Hall drift, Nature \textbf{578}, 381 (2020).

\bibitem{Bleu2018} O.~Bleu, D.~D.~Solnyshkov, and G.~Malpuech, Measuring the quantum geometric tensor in two-dimensional photonic and exciton-polariton systems, Phys.~Rev.~B \textbf{97}, 195422 (2018).


\bibitem{Romhanyi2015} J.~Romh\'anyi, G.~Burkard, and A.~P\'alyi, Subharmonic transitions and Bloch--Siegert shift in electrically driven spin resonance, Phys.~Rev.~B \textbf{92}, 054422 (2015).

\bibitem{Beijersbergen1992} M.~W.~Beijersbergen, R.~J.~C.~Spreeuw, L.~Allen, and J.~P.~Woerdman, Multiphoton resonances and Bloch--Siegert shifts observed in a classical two-level system, Phys.~Rev.~A \textbf{45}, 1810 (1992).

\bibitem{Silveri2017} M.~P.~Silveri, J.~A.~Tuorila, E.~V.~Thuneberg, and G.~S.~Paraoanu, Quantum systems under frequency modulation, Rep.~Prog.~Phys.~\textbf{80}, 056002 (2017).


\bibitem{Dong2008} P.~Dong, S.~F.~Preble, J.~T.~Robinson, S.~Manipatruni, and M.~Lipson, Inducing photonic transitions between discrete modes in a silicon optical microcavity, Phys.~Rev.~Lett.~\textbf{100}, 033904 (2008).

\bibitem{Wang2018} C.~Wang, M.~Zhang, X.~Chen, M.~Bertrand, A.~Shams-Ansari, S.~Chandrasekhar, P.~Winzer, and M.~Lon\v{c}ar, Integrated lithium niobate electro-optic modulators operating at CMOS-compatible voltages, Nature \textbf{562}, 101 (2018).

\bibitem{Zhang2019} M.~Zhang, C.~Wang, Y.~Hu, A.~Shams-Ansari, T.~Ren, S.~Fan, and M.~Lon\v{c}ar, Electronically programmable photonic molecule, Nat.~Photonics \textbf{13}, 36 (2019).

\bibitem{Valdez2022} F.~Valdez, V.~Mere, X.~Wang, N.~Boynton, T.~A.~Friedmann, S.~Arterburn, C.~Dallo, A.~T.~Pomerene, A.~L.~Starbuck, D.~C.~Trotter, A.~L.~Lentine, and S.~Mookherjea, 110 GHz, 110 mW hybrid silicon-lithium niobate Mach--Zehnder modulator, Sci.~Rep.~\textbf{12}, 18611 (2022).

\bibitem{Valdez2023} F.~Valdez, V.~Mere, and S.~Mookherjea, 100 GHz bandwidth, 1 volt integrated electro-optic Mach--Zehnder modulator at near-IR wavelengths, Optica \textbf{10}, 578 (2023).


\bibitem{Scully1997} M.~O.~Scully and M.~S.~Zubairy, \textit{Quantum Optics}. (Cambridge University Press, 1997).
  
\bibitem{Nation2012} P.~D.~Nation, J.~R.~Johansson, M.~P.~Blencowe, and F.~Nori, Colloquium: Stimulating uncertainty: Amplifying the quantum vacuum with superconducting circuits, Rev.~Mod.~Phys.~\textbf{84}, 1 (2012).

\bibitem{Galiffi2022} E.~Galiffi, R.~Tirole, S.~Yin, H.~Li, S.~Vezzoli, P.~A.~Huidobro, M.~G.~Silveirinha, R.~Sapienza, A.~Al\`u, and J.~B.~Pendry, Photonics of time-varying media, Adv.~Photonics \textbf{4}, 014002 (2022).


\bibitem{SM} See online Supplemental Materials.




\bibitem{Tran2017} D.~T.~Tran, A.~Dauphin, A.~G.~Grushin, P.~Zoller, and N.~Goldman, Probing topology by ``heating'': Quantized circular dichroism in ultracold atoms, Sci.~Adv.~\textbf{3}, e1701207 (2017).

\bibitem{Tran2018} D.~T.~Tran, N.~R.~Cooper, and N.~Goldman, Quantized Rabi oscillations and circular dichroism in quantum Hall systems, Phys.~Rev.~A \textbf{97}, 061602(R) (2018).

\bibitem{Asteria2019} L.~Asteria, D.~T.~Tran, T.~Ozawa, M.~Tarnowski, B.~S.~Rem, N.~Fl\"aschner, K.~Sengstock, N.~Goldman, and C.~Weitenberg, Measuring quantized circular dichroism in ultracold topological matter, Nat.~Phys.~\textbf{15}, 449 (2019).

\bibitem{Yu2020}
  M.~Yu, \textit{et al.}, Experimental measurement of the quantum geometric tensor using coupled qubits in diamond, Nat.~Sci.~Rev.~\textbf{7}, 254 (2020).

\bibitem{Spreeuw1990} R. J. C. Spreeuw, N. J. van Druten, M. W. Beijersbergen, E. R. Eliel, and J. P. Woerdman, Classical realization of a strongly driven two-level system, Phys. Rev. Lett. \textbf{65}, 2642 (1990).

\bibitem{Molesky2018} S.~Molesky, Z.~Lin, A.~Y.~Piggott, W.~Jin, J.~Vucković, and A.~W.~Rodriguez, Inverse design in nanophotonics, Nat.~Photonics \textbf{12}, 659 (2018).

\bibitem{Kroker2024} S.~Kroker, S.~Lanteri, O.~Miller, J.~Niegemann, and L.~Ramunno, Inverse design in photonics: Introduction, J.~Opt.~Soc.~Am.~B \textbf{41}, IDP1 (2024).














\end{thebibliography}
\end{document}